\documentclass[journal,twoside,web]{ieeecolor}
\usepackage{generic}
\usepackage{cite}
\usepackage{amsmath,amssymb,amsfonts}
\usepackage{graphicx}
\usepackage{textcomp}
\usepackage{xcolor}

\newcommand{\NOtwo}{NO$_2$}
\begin{document}

\title{Real-Time NO$_2$ Sensing From Tunneling-Limited PbS/rGO Microchemiresistors}

\author{Fernando Massa Fernandes, Gustave Ngueguim Donfack, and Beno\^{\i}t~Hackens%
\thanks{Manuscript received XXXX XX, 2026. This work was supported in part by SPW Research (Convention n$^{\circ}$ 2010243, BEWARE 2020 -- Appel 2), in part by VOCSens (n$^{\circ}$ BCE 0721.610.714), which also provided the CMOSEnvi chips, and in part by the ARC project DREAMS (21/26.116). B. Hackens is a Senior Research Associate of the F.R.S.-FNRS.}%
\thanks{F. M. Fernandes, G. Ngueguim Donfack, and B. Hackens are with the Institute of Condensed Matter and Nanosciences (IMCN/NAPS), Universit\'e catholique de Louvain, 1348 Louvain-la-Neuve, Belgium (e-mail: fernando.massa@uclouvain.be; gustave.ngueguim@student.uclouvain.be; benoit.hackens@uclouvain.be).}\endgraf}

\maketitle

\begin{abstract}
Room-temperature chemiresistive gas sensors require neither heaters nor optical components to operate, but their slow sorption kinetics can delay a reliable reading by more than an hour, making them impractical for real-time gas monitoring. We report real-time gas sensing with PbS-nanocrystal/reduced-graphene-oxide microchemiresistors made by a low-cost route compatible with integrated-circuit back-end processing: one-pot aqueous synthesis at room temperature, drop-coating on interdigitated electrodes, and material activation at $\leq$180~$^{\circ}$C. The observed exponential decrease of the resistance with temperature indicates hole tunneling through interface barriers that soften linearly with temperature. Linearizing the tunneling exponent in the \NOtwo{} coverage and adding first-order sorption kinetics yields a closed-form transfer function that converts the resistance and its time derivative into gas concentration in real time, including during the transients in which the resistance moves between steady states. When applied to six chemiresistors, the model yields reliable \NOtwo{} concentrations within 3--5~min of 200--500~ppb concentration steps, whereas the resistance itself takes an estimated 2--3.5~h to relax. The same approach could shorten the response time of other chemiresistive sensors and enable room-temperature gas monitoring in real time.
\end{abstract}


\section{Introduction}
\label{sec:introduction}
\IEEEPARstart{N}{itrogen} dioxide (\NOtwo) is a toxic traffic and combustion pollutant with an 8-h occupational exposure limit of 0.5~ppm in the EU \cite{eu2017}. Distributed monitoring requires sensors that are cheap, low power, and integrable on CMOS readout chips; price is the main obstacle to wide use \cite{filipovic2022,laksh2025}. Metal-oxide chemiresistors need heating to 100--450~$^{\circ}$C or UV-assisted desorption, which add MEMS or optoelectronic steps that complicate CMOS integration \cite{filipovic2022,pham2019}. Room-temperature sensors avoid these costs, but they need tens of minutes to hours to respond and recover below 1~ppm (the range for environmental and indoor monitoring) \cite{bulemo2025,mitri2020,hu2023}; readouts based on equilibrium power laws are therefore too slow \cite{yamazoe2008,gao2025}.

PbS nanocrystals (NCs) are effective room-temperature \NOtwo{} receptors \cite{mitri2020,hu2023}, and aqueous PbS films can now be grown directly on readout ICs \cite{li2026}. Reduced graphene oxide (rGO) adds a conductive bridge and mechanical backbone \cite{lu2009,robinson2008}. We previously related \NOtwo{} sorption in oxidized PbS NCs to their surface composition \cite{fernandes2026a} and proposed a barrier-based conversion formula for PbS-NC chemiresistors \cite{fernandes2026b}. Here, we derive the transfer function of a PbS-NC/rGO microsensor from its measured transport mechanism and show that it reads 200--500~ppb \NOtwo{} in minutes, not hours, without heaters or reaching the equilibrium resistance. This unlocks unheated CMOS-integrated chemiresistors for real-time use.

\section{Low-Cost, CMOS-Compatible Fabrication}
\label{sec:device}
The PbS/GO hybrid is synthesized in one pot, using water as the main solvent, at room temperature \cite{gustave2025}. Graphene oxide (GO, 13.68~mg in 60~mL water, sonicated 1~h) is mixed 1:1 with 0.1~M Pb(NO$_3$)$_2$. A 0.1~M solution of 2-mercaptoethanol is added as a short capping agent \cite{nabiyouni2012}, followed by 0.1~M Na$_2$S added drop-wise from a syringe pump. PbS nucleates on the GO sheets within about 3~h. Unlike hot-injection colloidal QDs \cite{kagan2016}, this route needs no organic solvents or ligand exchange.

\begin{figure}[!t]
\centerline{\includegraphics[width=\columnwidth]{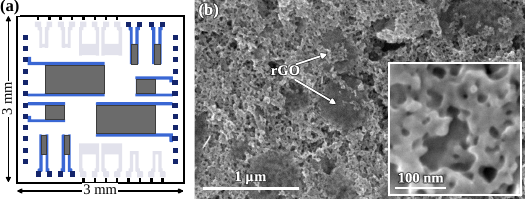}}
\caption{(a) Layout of the CMOSEnvi die with eight Ti/Au IDE pairs (gray) coated with the PbS/GO ink; pixel 1 is at the top left, numbered counterclockwise. (b) SEM image of the annealed and reduced PbS-NC/rGO layer: porous network of necked PbS NCs with embedded rGO layers (smooth, darker regions). Inset: necked 20--40-nm NCs (6$\times$ zoom).}
\label{fig1}
\end{figure}

The filtered ink is drop-cast with a computer-controlled microsyringe onto CMOSEnvi$^{\circledR}$ dies (VOCSens) held at 85--90~$^{\circ}$C [Fig.~\ref{fig1}(a)]. Each 3~mm $\times$ 3~mm die carries eight Ti/Au (20/200~nm) interdigitated electrode (IDE) pairs of three sizes (each forming one pixel), with 2-$\mu$m fingers and 5-$\mu$m gaps, on 300~nm of SiO$_2$ over an n-Si back gate \cite{berlin2022}. The layer is annealed in vacuum in five steps from 75 to 180~$^{\circ}$C, and GO is then reduced in aqueous ascorbic acid at 90~$^{\circ}$C for 3~h \cite{gustave2025}. The highest process temperature, 180~$^{\circ}$C, is well below the $\approx$400~$^{\circ}$C back-end-of-line budget \cite{filipovic2022}, so the layer can be added on top of a finished CMOS wafer. On annealing, the PbS particles grow from 10--15 to 20--40~nm (SEM), consistent with NC necking above 100~$^{\circ}$C \cite{liu2022}. The result is a porous network of PbS NCs on rGO sheets with a partially restored sp$^2$ network [Fig.~\ref{fig1}(b)] \cite{gustave2025}.

\section{Transport Physics and Band Diagram}
\label{sec:physics}
\begin{figure}[!t]
\centerline{\includegraphics[width=\columnwidth]{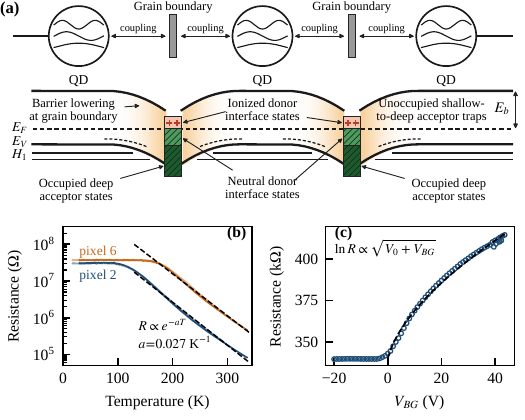}}
\caption{(a) Proposed band diagram of the PbS-NC/rGO network: QDs coupled across grain boundaries, with confined hole levels $H_1$. Donor-like interface states (Pb$^0$, undercoordinated Pb) bend $E_V$ and set the hole barrier $E_b$, which adsorbed \NOtwo{} lowers. (b) $R(T)$ of pixels 2 and 6 on cooling (dark) and heating (light), with $\ln R=c-aT$ fits (dashed). (c) $R$ versus back-gate voltage at 297~K (pixel~2) with fit (dashed).}
\label{fig2}
\end{figure}

Before these measurements, the sample was kept in ambient air for 24 weeks, during which PbS NCs slowly oxidize to Pb(OH)$_2$, sulfite, and sulfate \cite{cant2015}. As an accelerated-aging reference, PbS NC films made by the same route without GO were heated at 220~$^{\circ}$C in air. XPS then attributes only 6\% of the Pb~4f signal to PbS, 78\% to PbO$_x$ and PbSO$_x$, and 13\% to Pb$^0$ \cite{fernandes2026a}. This oxidized shell separates neighboring cores, dopes the NCs p-type, and places the Fermi level $E_F$ near the valence band $E_V$ \cite{fernandes2026a,jin2021}. Pb$^0$ and undercoordinated Pb form filled in-gap states \cite{giansante2017} that act as donors at grain boundaries and NC/rGO contacts. Their positive charge bends $E_V$ down into double-Schottky-type hole barriers of height $E_b$ \cite{grillo2021}, as sketched in the band diagram of Fig.~\ref{fig2}(a). At the Au electrodes, $E_V$ of PbS is expected to be pinned to the metal $E_F$ \cite{bloom2016}, so the contacts supply holes and the interparticle junctions limit transport.

Resistance-versus-temperature [$R(T)$] measurements (lock-in amplifier at 1~V, closed-cycle cryostat, vacuum) and gate sweeps (source-measure unit, 297~K, 2.5~V drain bias) identify how holes cross these barriers. First, between 330 and 150~K, $\ln R$ decreases linearly with $T$, with $a=0.0270$ and 0.0263~K$^{-1}$ for two pixels whose resistances differ sevenfold [Fig.~\ref{fig2}(b)]. Second, below about 100~K (pixel~2) and 170~K (pixel~6), $R$ saturates at a temperature-independent floor, as expected for elastic tunneling. Third, positive back-gate bias $V_{BG}$, which depletes holes, raises $R$ by 21\% at 40~V, whereas negative bias has no effect [Fig.~\ref{fig2}(c)]. These features indicate tunneling through barriers that soften with temperature, as expected for strongly coupled NC solids with a suppressed charging energy \cite{guyot2012,kagan2016}, rather than the hopping of weakly coupled arrays \cite{tran2005} (thermally assisted tunneling \cite{padovani1966} and lattice vibrations \cite{sheng1980} lower the barrier linearly, $\Delta E=\Delta E_0-\sigma T$). In a percolating network, $R$ is set by the critical junctions \cite{zabet2008}. For a junction of width $\Delta x$, $R=R_c\exp(2\beta\Delta x)\exp(E_A/k_BT)$ with $\beta=\sqrt{2m^*\Delta E}/\hbar$, where $\Delta E$ is the effective barrier height and $E_A$ is the charging energy. The forward sweep, used to limit bias stress \cite{osedach2012}, follows $\ln R=c+A_0\sqrt{V_0+V_{BG}}$ with $A_0=0.035$~V$^{-1/2}$ and $V_0=1.0\pm0.4$~V (0.4\% rms, versus 1.2\% for an exponential law). The $\sqrt{V_{BG}}$ dependence of $\ln R$ reflects $\beta\propto\sqrt{\Delta E}$.

\section{Transduction Model and Transfer Function}
\label{sec:model}
\NOtwo{} adsorbs on these oxidized and Pb-rich sites and forms nitrite and nitrate species that trap electrons \cite{fernandes2026a,baltrusaitis2012}. Their negative charge compensates the donor states and, like thermal softening, lowers the hole barrier: $\Delta E=\Delta E_0-\sigma T-\gamma\theta=\Delta E_0(1-b\theta-\varepsilon T)$, where $\theta\in[0,1]$ is the fractional coverage, $b=\gamma/\Delta E_0$, and $\varepsilon=\sigma/\Delta E_0$. With $E_A\rightarrow0$, this resistance becomes $\ln(R/R_c)=P\sqrt{1-b\theta-\varepsilon T}$, with $P=2\beta_0\Delta x$ and $\beta_0=\sqrt{2m^*\Delta E_0}/\hbar$. To first order in $\varepsilon T$, $\ln(R/R_c)\approx P\sqrt{1-b\theta}-P\varepsilon T/(2\sqrt{1-b\theta})$. Without \NOtwo{} ($\theta=0$), as in the $R(T)$ measurements in vacuum, this reduces to $\ln R=\ln R_c+P-aT$ with $a=P\varepsilon/2=\beta_0\Delta x\,\sigma/\Delta E_0$, the linear law of Fig.~\ref{fig2}(b); the measured $a$ thus fixes $Q\equiv aT=7.9$ at 296~K. Referred to this baseline, $R_0(T)=R_c\,e^{P}e^{-aT}$, the gas response is
\begin{equation}
\ln\frac{R}{R_0}=P\left(\sqrt{1-b\theta}-1\right)-Q\left(\frac{1}{\sqrt{1-b\theta}}-1\right). \label{eq:transd}
\end{equation}
As $P$ and $b$ cannot be separated at a single temperature, the fits fix $P=8Q$ ($\varepsilon T=1/4$); $P/Q=1$--16 gives the same fits and plateaus ($\pm2$~ppb). For small $\theta$, $\ln(R/R_0)\approx-\eta\theta$ with $\eta=b(P+Q)/2$. The coverage follows first-order kinetics in the concentration $\Gamma(t)$ \cite{brancher2020}, $d\theta/dt=A\,\Gamma(t)(1-\theta)-D\,\theta$. At constant $T$, \eqref{eq:transd} is inverted exactly, and the kinetics give the transfer function
\begin{equation}
\Gamma=\frac{\dot\Theta+D\Theta}{A(1-\Theta)},\;\; \Theta=\frac{1-s^2}{b},\;\; s=\frac{L+\sqrt{L^2+4PQ}}{2P}, \label{eq:conv}
\end{equation}
where $\Theta$ is the coverage inferred from the measured resistance and $L=\ln(R/R_0)+P-Q$. After a step change in concentration, $\theta$ relaxes with $\tau=1/(A\Gamma+D)$, so the raw resistance reacts slowly ($\tau\approx90$ and 55~min at 200 and 500~ppb; Sec.~\ref{sec:results}). It needs no equilibrium and only a few arithmetic operations, which suits on-chip implementation. $A$ and $D$ are material properties, whereas $R_0$ and $b$ depend on the local percolation path and are pixel specific \cite{li2022ppy}.

\section{Validation at 200--500 ppb}
\label{sec:results}
\begin{figure}[!t]
\centerline{\includegraphics[width=\columnwidth]{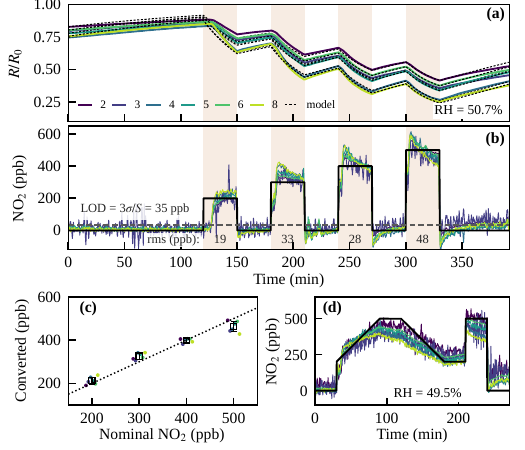}}
\caption{Validation on pixels 2--6 and 8 of die GO3 with the parameters of Table~\ref{tab1}. (a) Measured $R/R_0$ (solid) and model (dashed) for 30-min steps of 200--500~ppb (shaded). (b) Converted concentration (5-point mean), nominal profile (black), rms error of the six-pixel mean (last 15~min of each step), and limit of detection (dashed). (c) Plateaus: pixels (dots), mean $\pm$ s.d. (squares). (d) Ramp recorded two days later, converted per pixel without refitting.}
\label{fig3}
\end{figure}

Pixels 2--6 and 8 were tested simultaneously on a gas line with four mass-flow-controlled inputs (2.63~ppm \NOtwo/N$_2$, O$_2$, humidified N$_2$, and dry N$_2$). Resistance was logged every 9~s, unheated, at 22--24~$^{\circ}$C and 48--52\% RH. The sample received 30-min steps of 200--500~ppb separated by 30~min of air [black line in Fig.~\ref{fig3}(b)]. With $P=8Q$, shared $A$ and $D$ and per-pixel $b$ and $R_0$ (Table~\ref{tab1}) were fitted jointly to the nominal profile via \eqref{eq:conv} and to $\ln R(t)$ via \eqref{eq:transd} and the kinetics.

The model reproduces the resistance of every pixel within 2.4--3.1\% rms over 6.5~h [Fig.~\ref{fig3}(a)], including the drift in air between exposures; all pixels start from the same coverage, $\theta(0)=0.09$--0.10, without this being imposed.

The converted signals follow each step with an rms error of 45--76~ppb [Fig.~\ref{fig3}(b)]. The mean plateaus are 212, 326, 399, and 463~ppb ($R^2=0.98$, slope $S=0.82$), with a pixel-to-pixel spread of 2--8\% [Fig.~\ref{fig3}(c)]. The six-pixel mean reaches 90\% of its plateau 3--5~min after the 300--500-ppb steps begin (12~min for the first, owing to gas-line transit), whereas the raw resistance needs $\tau\ln10=127$--206~min. The noise in air of the six-pixel mean, $\sigma=10$~ppb, gives a limit of detection $3\sigma/S=35$~ppb.

On a 200--500--200-ppb ramp recorded two days later and converted without refitting [Fig.~\ref{fig3}(d)], all pixels follow the rising concentration ($R^2=0.92$ for the six-pixel mean). The most sensitive pixels (4, 8) then read 22--29\% low at 500~ppb and the least sensitive ones (2, 6) 25--40\% high on the falling ramp. Per-pixel $A$ and $D$ remove these differences but leave a common error ($-20$\% at 500~ppb, $+90$~ppb after gas removal), pointing to a second, more strongly binding class of sites \cite{fernandes2026a}.

\begin{table}[!t]
\caption{Parameters of the Joint Fit}
\label{tab1}
\footnotesize\setlength{\tabcolsep}{3pt}
\centering
\begin{tabular*}{\columnwidth}{@{\extracolsep{\fill}}lcccccc@{}}
\hline
Pixel & 2 & 3 & 4 & 5 & 6 & 8\\
\hline
$R_0$ (M$\Omega$) & 0.118 & 501 & 30.8 & 18.1 & 0.654 & 56.1\\
$b$ ($10^{-2}$) & 5.62 & 6.77 & 8.57 & 6.94 & 6.27 & 9.06\\
$\eta$ & 2.00 & 2.41 & 3.05 & 2.47 & 2.23 & 3.22\\
\hline
\end{tabular*}
\par\vspace{2pt}\noindent\parbox{\columnwidth}{\footnotesize Shared: $A=0.0232\pm0.0002$~ppm$^{-1}$min$^{-1}$, $D=(6.52\pm0.03)\times10^{-3}$~min$^{-1}$. Errors: $b$, $\pm1$\%; $R_0$, $\pm0.3$\%. IDE fingers, $\mu$m$^2$: 150, 500$\times$1050 (2, 6); 50, 250$\times$350 (3); 50, 50$\times$350 (4, 5, 8).}
\end{table}

\section{Conclusion}
We have shown how to speed up the readout of a room-temperature \NOtwo{} chemiresistor by deriving its transfer function from the measured transport physics. PbS-NC/rGO microchemiresistors conduct by hole tunneling through oxidized interparticle barriers that soften linearly with temperature. \NOtwo{} adsorbed on the oxidized, Pb-rich sites forms electron-trapping nitrite and nitrate species that compensate the interface donors and, like thermal softening, lower the hole barrier, so gas coverage and temperature enter the tunneling exponent on the same footing. Expanding this exponent links it to the gas response and yields an exactly invertible transfer function. Using the resistance and its time derivative, it reads 200--500~ppb \NOtwo{} within 3--5~min, during the resistance transient time, instead of waiting 2--3.5~h for stabilization, with a 35-ppb limit of detection. Aqueous synthesis, drop-coating, and activation at $\leq$180~$^{\circ}$C are compatible with CMOS back-end processing, and the readout needs only a few arithmetic operations. Requiring only tunneling-limited transport and simple sorption kinetics, the approach should extend to other NC chemiresistors.


\end{document}